\documentclass[aps,prx,reprint,superscriptaddress,longbibliography,nofootinbib,floatfix]{revtex4-2}

\usepackage[T1]{fontenc}
\usepackage{amsmath,amssymb,mathtools,bm}
\usepackage{graphicx}
\usepackage[ruled,linesnumbered,noend]{algorithm2e}
\SetKwBlock{MinimizeEnergy}{Minimize the effective energy}{}
\SetKwBlock{EstimateEntropy}{Estimate the entropy}{}
\usepackage{xcolor}
\usepackage{tikz}
\usetikzlibrary{arrows.meta}
\usepackage{xurl}
\usepackage[colorlinks=true,linkcolor=blue!50!black,citecolor=blue!50!black,urlcolor=blue!50!black]{hyperref}
\newcommand{\cE}{\mathcal{E}}
\newcommand{\Eeff}{\mathcal{E}_{\mathrm{eff}}}
\newcommand{\Teff}{T_{\mathrm{eff}}}

\begin{document}

\title{AtomLossFEED: decoding delayed erasures with an effective energy}

\author{Mingxin He}
\affiliation{Chen-Ning Yang Institute for Advanced Study, Tsinghua University, Beijing 100084, China}
\affiliation{Beijing Key Laboratory of Cold Atom Quantum Computation, Tsinghua University, Beijing 100084, China}
\affiliation{Qosmos Technology (Beijing) Co., Ltd, Beijing 100176, China}

\author{Yingfei Gu}
\affiliation{Chen-Ning Yang Institute for Advanced Study, Tsinghua University, Beijing 100084, China}
\affiliation{Beijing Key Laboratory of Cold Atom Quantum Computation, Tsinghua University, Beijing 100084, China}

\author{Chao Xu}
\email[Corresponding author: ]{xu-chao@tsinghua.edu.cn}
\affiliation{Chen-Ning Yang Institute for Advanced Study, Tsinghua University, Beijing 100084, China}
\affiliation{Beijing Key Laboratory of Cold Atom Quantum Computation, Tsinghua University, Beijing 100084, China}

\begin{abstract}
Atom loss is a leading source of errors in neutral-atom quantum computers.
In many experiments, it constitutes a delayed erasure: the lost atoms are identified only at readout, and the loss times remain unknown.
To find the most probable logical class, the decoder then has to sum over the loss times in addition to the fault configurations.
Here we treat the loss times in the spirit of the \emph{Born--Oppenheimer approximation}: we sum over them at each fixed fault configuration, which yields an effective energy for the faults.
In terms of the effective energy, the decoding problem retains the form it has without loss, namely the search for the logical class of lowest free energy.
We therefore introduce the AtomLossFEED decoder, which extends the free energy estimator for decoding (FEED) to atom loss and evaluates the effective energy by belief propagation over the loss times.
As a post-processor, it can be combined with any decoder that returns fault configurations.
On the $[[144,12,12]]$ bivariate bicycle code under circuit-level noise with loss and Pauli errors in equal parts, AtomLossFEED achieves a logical error rate $3.6$ to $5.6$ times lower than reported for BLT-8, a recent latency-limited decoder that combines a neural network with belief propagation, at physical error rates from $0.2\%$ to $0.6\%$.
On surface codes, AtomLossFEED matches the reported accuracy of most-likely-error decoding by integer programming.
\end{abstract}

\maketitle

\section{Introduction and main result}
\label{sec:intro}

Reconfigurable atom arrays are a promising platform for quantum error correction: they offer a large number of qubits with the long-range connectivity that high-rate quantum codes require. 
However, atom loss is a leading source of errors, accounting for about half or more of them in recent experiments~\cite{Bluvstein2026,Evered2026,AtomComputing2026}. 
Unlike a Pauli error, the loss of an atom cancels all subsequent gates on it until the atom is read out and replaced.
Some losses can be detected mid-circuit, but in many experiments a loss is detected only at readout, and is called a \emph{delayed erasure}~\cite{Bluvstein2026,AtomComputing2026}.
The decoder then knows which atoms have been lost, but not when, and therefore not which gates have been canceled. 

To address this issue, some decoders assign a fixed probability to each fault before they use the syndrome, by averaging over the possible loss times, and thus obtain a detector error model (DEM)~\cite{Gidney2021} of independent faults~\cite{Perrin2025,Baranes2026}.
Others use the syndrome to narrow down the loss time~\cite{Liu2026envelope,Liu2026blt,Guo2026,Liu2026bmpe,Wang2026}.
Neural networks have also been trained to predict the logical class directly from the measurement results~\cite{Wang2026bianque,Staples2026,Liang2026,Chen2026}.

Ideally, a decoder would return the logical class with the largest posterior probability.
Without loss, this probability is a sum over all fault configurations of the class, and its negative logarithm is the free energy of a statistical-mechanics model in units of its temperature~\cite{Dennis2002,Chubb2021}.
Atom loss adds a second sum, over the loss times.
Here we carry out this sum at each fixed fault configuration and absorb it into an effective energy of the configuration.
The effective energy retains the correlations between faults that the unknown loss times induce, which are neglected if the probability of each fault is averaged separately.
The sum over the loss times can be approximated efficiently by belief propagation (BP)~\cite{Yedidia2005}, because each loss time is coupled to only a few others.

\begin{figure}[!t]
\centering
\begin{tikzpicture}[x=1cm,y=1cm,
  declare function={
    base(\x)=1.20+0.10*(2*\x-1)^2-0.55*exp(-((\x-0.27)/0.09)^2)-0.98*exp(-((\x-0.68)/0.10)^2)+0.035*cos(deg(26*\x));
    shift(\x,\c)=0.36*(1-exp(-((\x-\c)/0.30)^2));
    weight(\x,\c)=exp(-shift(\x,\c)/0.17);
    eff(\x)=base(\x)-0.17*ln((weight(\x,0.08)+weight(\x,0.36)+weight(\x,0.64)+weight(\x,0.92))/4);
    morse(\x)=1.05*(1-exp(-5*(\x-0.32)))^2;},
  every node/.style={font=\footnotesize,inner sep=1pt},
  box/.style={draw=eeEdge,fill=eePanel,rounded corners=2pt,line width=0.5pt},
  curve/.style={eeSlate,line width=1.4pt,line cap=round},
  axis/.style={black!75,line width=0.6pt,-{Stealth[length=4pt,width=3.4pt]}},
  wire/.style={eeSlate,line width=0.8pt},
  lead/.style={line width=0.4pt},
  scale arrow/.style={line width=0.7pt,{Stealth[length=3pt,width=2.8pt]}-{Stealth[length=3pt,width=2.8pt]}},
  big/.style={eeText,line width=1.2pt,-{Stealth[length=5.5pt,width=5.5pt]}}]
  \definecolor{eeSoft}{RGB}{222,156,30}
  \definecolor{eeText}{RGB}{160,106,10}
  \definecolor{eeStiff}{RGB}{200,48,40}
  \definecolor{eeSlate}{RGB}{84,96,112}
  \definecolor{eePanel}{RGB}{246,248,252}
  \definecolor{eeEdge}{RGB}{203,210,224}
  \definecolor{eeLand}{RGB}{238,239,240}
  \newcommand{\cloud}[5]{\foreach \i in {1,...,40}{%
    \fill[eeSoft,opacity=#5] (#1,#2) ellipse [x radius={#3*0.40*sqrt(-2*ln(\i/41))}, y radius={#4*0.40*sqrt(-2*ln(\i/41))}];}}
  \node[anchor=west] at (0,6.20) {(a) Born--Oppenheimer approximation};
  \draw[box] (0,3.55) rectangle (3.45,5.95);
  \cloud{1.05}{4.74}{0.92}{0.84}{0.028}
  \cloud{2.40}{4.74}{0.92}{0.84}{0.028}
  \cloud{1.725}{4.74}{1.05}{0.58}{0.018}
  \shade[ball color=eeStiff] (1.05,4.74) circle [radius=0.17];
  \shade[ball color=eeStiff] (2.40,4.74) circle [radius=0.17];
  \node[eeText] at (1.725,5.74) {light electrons};
  \node[eeStiff] at (1.725,3.76) {heavy nuclei};
  \draw[big] (3.62,4.74) -- (5.16,4.74);
  \node[eeText] at (4.36,4.96) {integrate out};
  \node[eeText] at (4.36,4.53) {electrons};
  \fill[eeLand] plot[domain=0.156:1,samples=61,smooth] ({5.72+2.8*\x},{3.98+1.02*morse(\x)}) -- (8.52,3.86) -- ({5.72+2.8*0.156},3.86) -- cycle;
  \draw[curve] plot[domain=0.156:1,samples=61,smooth] ({5.72+2.8*\x},{3.98+1.02*morse(\x)});
  \shade[ball color=eeStiff] ({5.72+2.8*0.32},4.095) circle [radius=0.12];
  \draw[axis] (5.72,3.86) -- (5.72,6.0);
  \draw[axis] (5.72,3.86) -- (8.62,3.86);
  \node[rotate=90] at (5.52,4.93) {energy};
  \node at (7.12,3.66) {nuclear distance};
  \node[eeSlate] at (7.52,5.36) {effective energy};
  \node[anchor=west] at (0,3.05) {(b) Atom loss (this work)};
  \draw[box] (0,0.30) rectangle (3.45,2.80);
  \cloud{1.94}{1.55}{1.30}{0.46}{0.040}
  \foreach \y in {2.12,0.98}{\draw[wire] (0.32,\y) -- (3.20,\y);}
  \draw[wire] (0.32,1.55) -- (0.89,1.55);
  \foreach \xa/\xb/\o in {0.89/1.31/0.90,1.31/1.73/0.66,1.73/2.15/0.44,2.15/2.57/0.26,2.57/3.00/0.12}{%
    \draw[wire,opacity=\o] (\xa,1.55) -- (\xb,1.55);}
  \foreach \xg/\ya/\yb/\o in {0.68/2.12/1.55/1,1.10/1.55/0.98/0.90,1.52/2.12/1.55/0.66,1.94/1.55/0.98/0.44,2.36/2.12/1.55/0.26,2.78/1.55/0.98/0.14}{%
    \draw[wire,opacity=\o] (\xg,\ya) -- (\xg,\yb);
    \fill[eeSlate,opacity=\o] (\xg,\ya) circle [radius=0.045] (\xg,\yb) circle [radius=0.045];}
  \foreach \xt in {1.31,1.73,2.15,2.57}{\draw[eeText,line width=0.7pt,fill=white] (\xt,1.55) circle [radius=0.08];}
  \foreach \y in {2.12,1.55,0.98}{\shade[ball color=eeSlate!55] (0.32,\y) circle [radius=0.10];}
  \draw[eeText,dash pattern=on 1.2pt off 1pt,line width=0.6pt] (3.20,1.55) circle [radius=0.10];
  \shade[ball color=eeStiff] (1.94,2.12) circle [radius=0.12];
  \shade[ball color=eeStiff] (2.36,0.98) circle [radius=0.12];
  \node[eeText] at (1.725,2.57) {soft loss time};
  \node[eeStiff] at (1.725,0.53) {stiff faults};
  \draw[axis] (0.32,0.10) -- (1.02,0.10);
  \node[anchor=west] at (1.08,0.10) {time};
  \draw[big] (3.62,1.55) -- (5.16,1.55);
  \node[eeText] at (4.36,1.77) {integrate out};
  \node[eeText] at (4.36,1.34) {loss time};
  \fill[eeLand] plot[domain=0:1,samples=61,smooth] ({5.72+2.8*\x},{0.72+1.08*eff(\x)}) -- (8.52,0.30) -- (5.72,0.30) -- cycle;
  \foreach \c in {0.08,0.36,0.64,0.92}{%
    \draw[eeSoft,line width=0.5pt] plot[domain=0:1,samples=61,smooth] ({5.72+2.8*\x},{0.72+1.08*(base(\x)+shift(\x,\c))});}
  \draw[curve] plot[domain=0:1,samples=61,smooth] ({5.72+2.8*\x},{0.72+1.08*eff(\x)});
  \shade[ball color=eeStiff] ({5.72+2.8*0.675},{0.835+1.08*eff(0.675)}) circle [radius=0.12];
  \draw[axis] (5.72,0.30) -- (5.72,2.95);
  \draw[axis] (5.72,0.30) -- (8.62,0.30);
  \node[rotate=90] at (5.52,1.55) {energy};
  \node at (7.12,0.10) {fault configuration $e$};
  \node[eeSlate] at (7.14,2.76) {effective energy $\mathcal{E}_{\mathrm{eff}}$};
  \draw[eeSlate,lead] (7.02,2.61) -- (7.02,{0.74+1.08*eff(0.4643)});
  \node[eeText] at (6.80,0.50) {fixed loss times};
  \draw[eeText,lead] (6.30,0.65) -- (6.30,1.62);
  \draw[eeText,scale arrow] (8.40,{0.72+1.08*(base(0.957)+shift(0.957,0.92))}) -- (8.40,{0.72+1.08*(base(0.957)+shift(0.957,0.08))});
  \node[eeText] at (8.19,1.40) {$\sim\!T_{\mathrm{eff}}$};
  \draw[eeText,lead] (8.40,1.56) -- (8.40,{0.70+1.08*(base(0.957)+shift(0.957,0.92))});
  \draw[eeStiff,lead,dash pattern=on 1pt off 1pt] (6.93,{0.72+1.08*eff(0.675)}) -- (7.50,{0.72+1.08*eff(0.675)});
  \draw[eeStiff,scale arrow] (7.02,{0.72+1.08*eff(0.675)}) -- (7.02,{0.72+1.08*eff(0.4643)-0.03});
  \node[eeStiff] at (6.74,1.46) {$\sim\!1$};
\end{tikzpicture}%
\caption{Origin of the effective energy (schematic).
(a) In the Born--Oppenheimer approximation, the light electrons (yellow) are integrated out at fixed positions of the heavy nuclei (red), which leaves an effective energy for the nuclei.
(b) Here, an atom is found missing at readout (dashed circle).
Its unknown loss time (yellow; circles mark possible values) is integrated out at a fixed fault configuration $e$ (red), which leaves an effective energy for the faults.
The vertical arrows mark the energy scales of the loss time ($\sim\Teff$) and of a fault ($\sim1$).}
\label{fig:picture}
\end{figure}
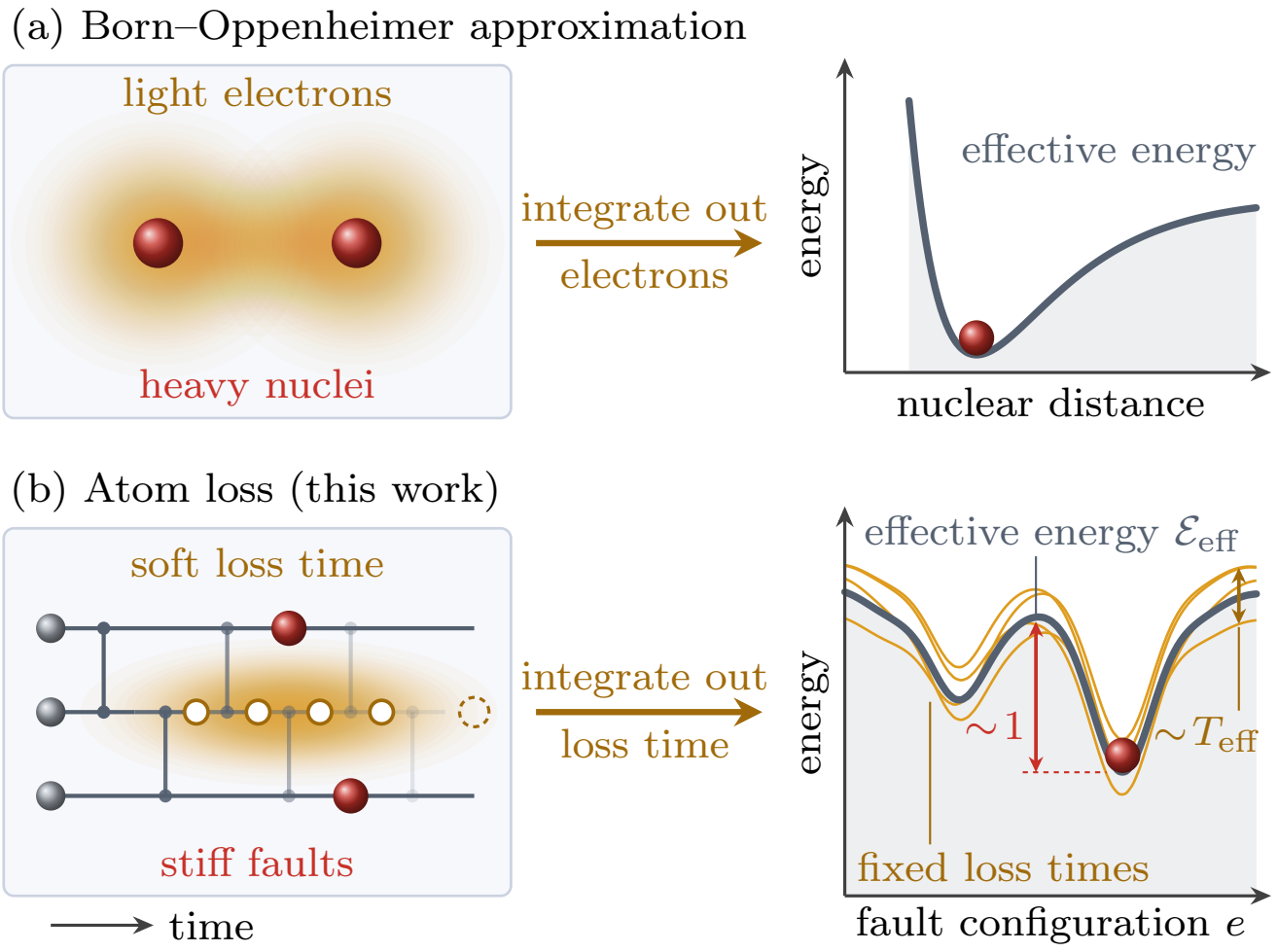

Summing over the loss times at fixed faults follows the idea of the Born--Oppenheimer approximation, with the loss times in the role of the light electrons and the faults in that of the heavy nuclei (Fig.~\ref{fig:picture}).
In both cases, the variables that change easily are integrated out, while those that are hard to change are held fixed.
The loss times are soft degrees of freedom: moving one past a canceled gate that causes no error changes the energy by only about $\Teff\ln2$, less than the effective temperature $\Teff$ of the model.
Several loss times therefore contribute with similar weights, and we sum over them instead of taking the most likely one.
The faults are stiff: each costs an energy of order one, well above $\Teff$, which is less than $0.2$ at physical error rates below one percent.
The relevant configurations thus stay close to the minima of the effective energy.

With the effective energy, the decoding problem has the same form as without loss.
We can therefore use the free energy estimator for decoding (FEED)~\cite{He2026}, which lowers the energy of candidate configurations by local moves and estimates the free energy of each class from the configurations around its lowest minimum.
Each move flips only a few faults, so that the sum over the loss times is updated only near them.
We call the resulting decoder AtomLossFEED.
Like FEED, it is a post-processor: the candidates can come from any decoder that returns fault configurations.
Here we generate them with randomly perturbed BP.

We compare AtomLossFEED with published decoders on the circuits and noise models of the respective papers (Table~\ref{tab:noise}).
For the $[[144,12,12]]$ bivariate bicycle code~\cite{Bravyi2024}, known as the gross code, its logical error rate is $3.6$ to $5.6$ times lower than reported for BLT-8~\cite{Liu2026blt}, which combines a neural network with BP limited to $8$~ms [Fig.~\ref{fig:results}(a)].
For surface codes, it is $1.3$ to $2.2$ times lower than reported for BMPE~\cite{Liu2026bmpe}, which combines BP with matching, and as low as reported for most-likely-error decoding by an integer program~\cite{Liu2026envelope,Liu2026bmpe} [Fig.~\ref{fig:results}(b)].
At a physical error rate of $0.6\%$, the mean decoding time per shot of the gross code is $8.2$~ms on a single thread of an AMD Ryzen 9 9950X CPU.

Section~\ref{sec:energy} derives the effective energy, Sec.~\ref{sec:decoder} describes the decoder, and Sec.~\ref{sec:discussion} discusses its scope.

\section{Decoding problem and effective energy}
\label{sec:energy}

We first recall the decoding problem without atom loss, and then include the loss times.

\subsection{Without atom loss}
\label{sec:problem}

\begin{figure}[!t]
\centering
\includegraphics[width=\columnwidth]{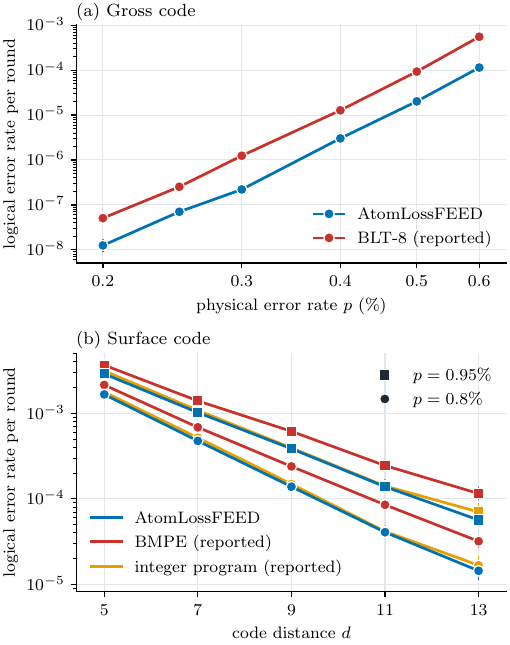}
\caption{Logical error rate per round for loss and Pauli errors in equal parts.
(a) $[[144,12,12]]$ gross code over $12$ rounds.
(b) Surface code of distance $d$ over $3d$ rounds.
The integer program nearly coincides with AtomLossFEED.
The rates of the other decoders are taken from the respective papers and were obtained with different shots~\cite{Liu2026blt,Liu2026bmpe}.
All rates follow the definitions of these papers: if $P$ is the probability that any logical qubit is wrong after a whole shot, they are $1-(1-P)^{1/12}$ in (a) and $[1-(1-2P)^{1/(3d)}]/2$ in (b).
Error bars show $95\%$ confidence intervals.}
\label{fig:results}
\end{figure}

\begin{table}[!t]
\caption{Circuits and noise models of the comparisons in Fig.~\ref{fig:results} at a physical error rate $p$.
Pauli errors are flips for resets and readouts, and depolarizing noise otherwise.}
\label{tab:noise}
\begin{ruledtabular}
\begin{tabular}{@{}lcccc@{}}
 & \multicolumn{2}{c}{Gross code~\cite{Liu2026blt}} & \multicolumn{2}{c}{Surface code~\cite{Liu2026bmpe}}\\
\hline
Memory & \multicolumn{2}{c}{$Z$ and $X$} & \multicolumn{2}{c}{$Z$}\\
Rounds & \multicolumn{2}{c}{$12$} & \multicolumn{2}{c}{$3d$}\\
New data atoms & \multicolumn{2}{c}{every 4 rounds} & \multicolumn{2}{c}{Mid-SWAP~\cite{Liu2026envelope}}\\
\hline
 & Pauli & Loss & Pauli & Loss\\
Reset & $p/2$ & $p/2$ & $p/2$ & $p/4$\\
One-qubit gate & $p/2$ & $p/2$ & -- & --\\
Two-qubit gate & $p/2$ & & $p/2$ & \\
\quad each atom & & $p/4$ & & $p/4$\\
\quad both atoms & & $p/4$ & & --\\
Idle step & $p/20$ & $p/20$ & $p/2$ & $p/4$\\
Readout & $p/2$ & -- & $p/2$ & --\\
\hline
Wrong loss flag & \multicolumn{2}{c}{--} & \multicolumn{2}{c}{$p/4$}\\
Lost atom read as & \multicolumn{2}{c}{$0$} & \multicolumn{2}{c}{random}\\
\end{tabular}
\end{ruledtabular}
\end{table}

\begin{figure*}[t]
\centering
\includegraphics[width=\textwidth]{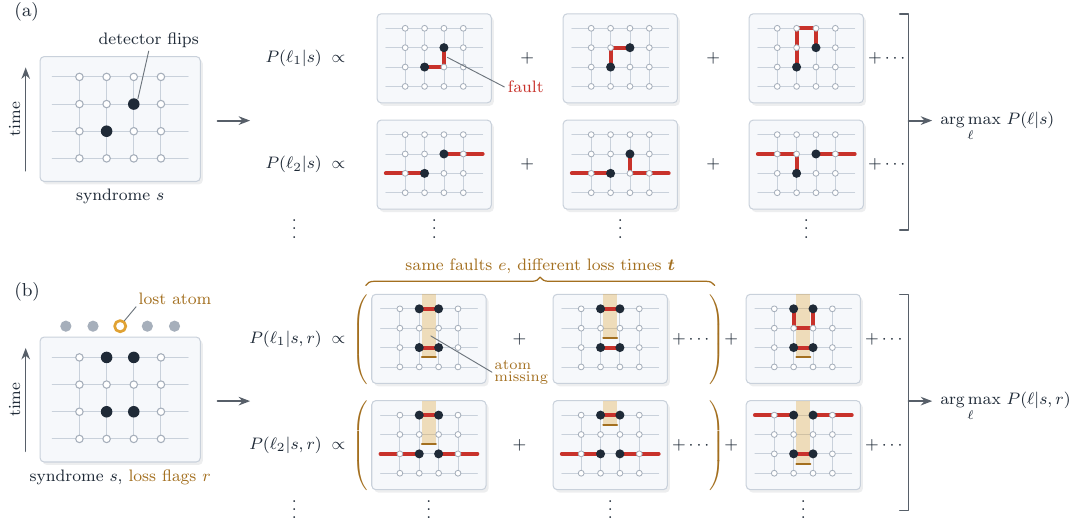}
\caption{The decoding problem (a) without and (b) with atom loss.
Vertices represent detectors (black if flipped), and edges represent fault mechanisms (red if they occur).
In (a), the input is the syndrome $s$, and the posterior probability of a logical class $\ell$ is a sum over all its fault configurations $e$ with this syndrome.
In (b), the input also includes the loss flags $r$, and the posterior probability involves an additional sum over the unknown loss times $\bm{t}$ (lower ends of the shaded bands).}
\label{fig:decoding}
\end{figure*}

Without atom loss, the DEM describes the noise of the circuit by independent fault mechanisms, where mechanism $j$ occurs with probability $p_j$.
A fault configuration is a binary vector $e$, with $e_j=1$ if mechanism $j$ occurs and $e_j=0$ otherwise.
It determines the syndrome $s=De$ and the logical class $\ell=Oe$, both modulo 2,
where the binary matrices $D$ and $O$ specify the detectors and the logical observables flipped by each mechanism.
The probability of $e$ takes the form of a Boltzmann factor,
\begin{equation}
\begin{split}
  P(e)&=\prod_j p_j^{e_j}(1-p_j)^{1-e_j}\propto\exp[-\cE(e)/\Teff] ,\\
  \cE(e)&=\sum_j w_j e_j ,
\end{split}
  \label{eq:noloss}
\end{equation}
where $w_j=\Teff/T_j$ is the energy of fault $j$.
As in FEED~\cite{He2026}, $T_j=1/\ln[(1-p_j)/p_j]$ is the local temperature of mechanism $j$, and $\Teff=1/\ln[(1-p/2)/(p/2)]$ is the effective temperature set by the Pauli error rate $p/2$, half of the physical error rate $p$ (Table~\ref{tab:noise}).
The energies $w_j$ are of order one, so that $\cE(e)$ roughly counts the faults in $e$.

The \emph{decoding problem} is to determine, from the syndrome $s$, the logical class $\ell$ of the fault configuration that has occurred [Fig.~\ref{fig:decoding}(a)].
Since many configurations of different classes share the same syndrome, we look for the class with the largest posterior probability $P(\ell|s)$, that is, with the lowest free energy
\begin{equation}
  F_\ell=-\Teff\ln\sum_{e\in\ell}\exp[-\cE(e)/\Teff] ,
  \label{eq:freeclass}
\end{equation}
where $e\in\ell$ denotes all configurations with $De=s$ and $Oe=\ell$.

\subsection{With atom loss}
\label{sec:effective}

We now include atom loss and first take the loss times $\bm{t}$ as known, where $t_a$ is the circuit location at which atom $a$ is lost.
The loss of an atom cancels all subsequent gates on it, which flips some detectors at random.
These flips are covered by the \emph{Pauli envelope} of the loss~\cite{Liu2026envelope}, a set of Pauli errors in the circuit without loss.
The DEM already contains these errors, so that atom loss leaves the matrices $D$ and $O$ unchanged and affects only the probabilities of the fault configurations.

Let $R_{\bm{t}}$ denote the set of mechanisms that the losses make random, each of which occurs with probability $1/2$, as verified numerically for single losses~\cite{Liu2026bmpe,Wang2026}.
We treat them as independent, and all other mechanisms as in the circuit without loss.
This neglects that the random errors on different lost atoms can be correlated, and that the loss of an atom also changes the effect of Pauli errors on it.
At known loss times, both approximations together raise the logical error rate of the gross code by at most $4.2\%$ at a physical error rate of $0.6\%$, consistent with earlier tests on this code~\cite{Liu2026blt}.
As in Eq.~\eqref{eq:noloss}, the probability of a configuration then takes the form $P(e|\bm{t})\propto\exp[-\cE_{\bm{t}}(e)/\Teff]$, with
\begin{equation}
\begin{split}
  \cE_{\bm{t}}(e)&=\sum_jw_je_j+\sum_{j\in R_{\bm{t}}}\bigl\{\Teff\ln[2(1-p_j)]-w_je_j\bigr\}\\
  &=\cE(e)-\Teff\sum_{j\in R_{\bm{t}}}\ln\varphi_j(e_j) ,
\end{split}
  \label{eq:Et}
\end{equation}
where the omitted prefactor is independent of $e$ and $\bm{t}$, and
\begin{equation}
  \varphi_j(e_j)=\frac{P(e_j|j\in R_{\bm{t}})}{P(e_j|j\notin R_{\bm{t}})}=\frac{1/2}{p_j^{e_j}(1-p_j)^{1-e_j}}
  \label{eq:phi}
\end{equation}
is the factor by which the probability of $e_j$ changes if the losses make mechanism $j$ random.

For a delayed erasure, the decoder receives only the syndrome $s$ and the loss flags $r$, which indicate the lost atoms but not the loss times [Fig.~\ref{fig:decoding}(b)].
The probability of a configuration is then a sum over the loss times, $P(e|r)=\sum_{\bm{t}}P(\bm{t}|r)\,P(e|\bm{t})\propto\exp[-\Eeff(e)/\Teff]$, with the \emph{effective energy}
\begin{equation}
  \Eeff(e)=-\Teff\ln \left( \sum_{\bm{t}}P(\bm{t}|r)\exp[-\cE_{\bm{t}}(e)/\Teff] \right) ,
  \label{eq:Eeff}
\end{equation}
where the probability $P(\bm{t}|r)$ of the loss times follows from the loss rates of the circuit.
If the flags can be wrong, as for the surface code in Table~\ref{tab:noise}, we also sum over whether each atom has been lost at all, weighted with the error rates of the flags.

With $\Eeff$ in place of $\cE$ in Eq.~\eqref{eq:freeclass}, the class with the largest posterior probability $P(\ell|s,r)$ is again the one with the lowest free energy $F_\ell$.
Unlike $\cE(e)$, the effective energy is not a sum of single-fault energies, because the unknown loss times correlate the faults.

\section{Free energy estimation with \texorpdfstring{\NoCaseChange{AtomLossFEED}}{AtomLossFEED}}
\label{sec:decoder}

\begin{algorithm}[t]
\caption{AtomLossFEED}
\label{alg:decoder}
\KwIn{DEM $(D,O,\{p_j\})$, loss rates, loss flags $r$, candidates $C$ with the syndrome $s$}
\KwOut{logical class $\ell$}
\MinimizeEnergy{
  \ForEach{$e\in C$}{
    calculate $\Eeff(e)$ by BP over the loss times\;
    descend to a local minimum of $\Eeff$ by flipping DEM stabilizers, with local updates\;
  }
  $v_\ell\leftarrow$ lowest minimum in each class $\ell$\;
}
\EstimateEntropy{
  $S_\ell\leftarrow$ local entropy from configurations around $v_\ell$\;
}
\Return $\arg\min_\ell\,[\Eeff(v_\ell)-\Teff S_\ell]$\;
\end{algorithm}

The free energies in Eq.~\eqref{eq:freeclass} still involve a sum over exponentially many configurations, which is \#P-hard to evaluate in general~\cite{Iyer2015}.
FEED~\cite{He2026} is a post-processor that estimates them from candidate configurations with the measured syndrome.
It lowers each candidate to a local minimum of the energy, and includes the configurations around the lowest minimum of each class through a local entropy.
AtomLossFEED applies the same procedure to the effective energy (Algorithm~\ref{alg:decoder}),
\begin{equation}
  F_\ell\approx\Eeff(v_\ell)-\Teff S_\ell ,
  \label{eq:twosteps}
\end{equation}
where $v_\ell$ is the lowest minimum of class $\ell$ and $S_\ell$ its local entropy.

The candidates are only starting points.
We generate them with randomly perturbed BP~\cite{Poulin2008,He2026} on a DEM in which the probability of each mechanism is averaged over the loss times, given the syndrome and the loss flags.
If this DEM already clearly favors one class, we return this class without calculating effective energies.
This saves time, but raises the logical error rate by about $5\%$ for the gross code at a physical error rate of $0.6\%$.

Both parts of Algorithm~\ref{alg:decoder} require the effective energies of many configurations, each of which contains the sum over $\bm{t}$ in Eq.~\eqref{eq:Eeff}.
This sum is tractable for two reasons: each loss time is coupled to only a few others, so that BP applies, and the configurations differ in only a few faults, so that a local update suffices.

Inserting Eq.~\eqref{eq:Et} into Eq.~\eqref{eq:Eeff} separates the sum over the loss times from the energy without loss,
\begin{equation}
\begin{split}
  \Eeff(e)&=\cE(e)-\Teff\ln Z(e) ,\\
  Z(e)&=\sum_{\bm{t}}P(\bm{t}|r)\prod_{j\in R_{\bm{t}}}\varphi_j(e_j) .
\end{split}
  \label{eq:factors}
\end{equation}
By Eq.~\eqref{eq:phi}, loss times that make mechanism $j$ random are favored if the fault occurs, $\varphi_j(1)=1/(2p_j)\gg1$, and disfavored if it does not, $\varphi_j(0)\approx1/2$.

Two loss times are coupled in $Z(e)$ only if a gate can lose both atoms at once [a factor in $P(\bm{t}|r)$], or if both determine whether the same mechanism $j$ is random [the factor $\varphi_j(e_j)$].
The sum $Z(e)$ is therefore the partition function of a sparse factor graph with one variable $t_a$ for each atom that may have been lost.
We evaluate it by BP, which gives $\ln Z(e)$ in the Bethe approximation~\cite{Yedidia2005} and is exact if the graph has no loops.

As in FEED~\cite{He2026}, the descent uses local moves that flip \emph{DEM stabilizers}, that is, configurations
\begin{equation*}
  g\in\mathcal{S}_{\mathrm{DEM}}\coloneqq\ker D\cap\ker O ,
\end{equation*}
which preserve the syndrome and the logical class.
Atom loss leaves $D$ and $O$, and hence these moves, unchanged.
In each step, we compare many moves of low weight and flip the one that lowers $\Eeff$ most, until a local minimum is reached.

\begin{figure}[t]
\centering
\includegraphics[width=\columnwidth]{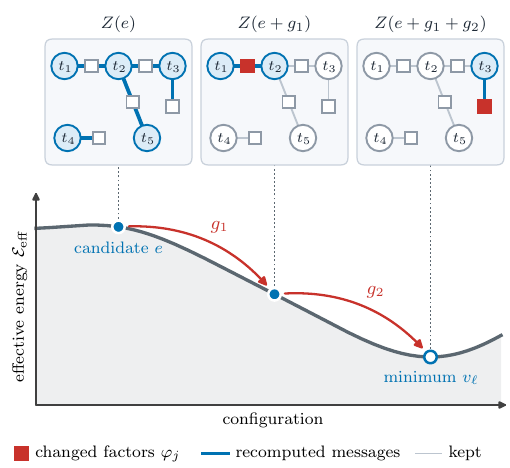}
\caption{Greedy descent with local updates (schematic).
The moves $g$ lower the effective energy, here from a candidate $e$ to the lowest minimum $v_\ell$ of its class.
The factor graphs represent the sum $Z$ over the loss times $t_a$ (circles) at each configuration [Eq.~\eqref{eq:factors}]; squares represent the factors.
After a full calculation of the BP messages (left), each move changes only a few factors $\varphi_j$, and the messages are recomputed outward from them until the changes become negligible (only the first step is drawn).}
\label{fig:landscape}
\end{figure}

By Eq.~\eqref{eq:factors}, a move changes the effective energy by
\begin{equation}
\begin{split}
  \Eeff(e+g)-\Eeff(e)&=\cE(e+g)-\cE(e)\\
  &\quad-\Teff\ln\frac{Z(e+g)}{Z(e)} .
\end{split}
  \label{eq:move}
\end{equation}
The difference $\cE(e+g)-\cE(e)$ involves only the energies $w_j$ of the flipped faults.
In $Z$, only the factors $\varphi_j$ of these faults change.
We therefore recompute the BP messages outward from them until the changes fall below $0.1\%$ (Fig.~\ref{fig:landscape}).
In our tests, this cutoff changes $\ln Z$ by less than $10^{-6}$.

The local entropy $S_\ell$ accounts for the other configurations of the class around $v_\ell$.
Their number grows exponentially with the size of the circuit, because changes of $v_\ell$ at distant places can be combined freely.
We therefore list only the \emph{connected} changes $c\in\mathcal{S}_{\mathrm{DEM}}$ of low energy, in which all faults are linked through common detectors, and sum over their combinations,
\begin{equation}
  S_\ell=\ln\sum_{\Gamma}\prod_{c\in\Gamma}\exp\{[\Eeff(v_\ell)-\Eeff(v_\ell+c)]/\Teff\} ,
  \label{eq:minima}
\end{equation}
where $\Gamma$ runs over all sets of such changes that are not linked with each other.
Similar sums over separate local changes have been used without atom loss~\cite{Jones2024,Agia2026}.

\section{Summary and discussion}
\label{sec:discussion}
We have shown that atom loss at unknown times can be absorbed into an effective energy of the fault configurations.
The decoding problem then keeps the form it has without loss, and the free energies of the logical classes can be estimated with FEED.
With candidates from perturbed BP, the resulting decoder AtomLossFEED reaches a lower logical error rate than reported for two recent decoders based on BP, and one as low as reported for an integer program~\cite{Liu2026envelope,Liu2026bmpe,Liu2026blt}.
Since AtomLossFEED is a post-processor, candidates from other decoders, including those developed for atom loss, can be refined in the same way.

Summing over the loss times at fixed faults resembles the Born--Oppenheimer approximation, but is itself exact, because the loss times and the faults are classical variables.
The sum over the faults, in contrast, is restricted to the configurations around the lowest minimum of each class, since an additional fault costs much more energy than the effective temperature.

This approach requires only that the unknown variables change the probabilities of the faults, but not their effects, and that each of them is coupled to only a few others.
For atom loss, the second condition holds with high probability at small $p$ if the atoms are replaced regularly, because lost atoms are then rare and mostly far apart.
Other errors that are detected with a delay, such as leakage, may be treated in the same way where both conditions hold.

\begin{acknowledgments}
This work is supported by the National Natural Science Foundation of China (Grant No.~12575022), the Scientific Research Innovation Capability Support Project for Young Faculty (Grant No.~ZY2025157), the Shanghai Committee of Science and Technology (Grant No.~25LZ2600800), and the Tsinghua Dushi Program.
\end{acknowledgments}

\section*{Data availability}
AtomLossFEED is part of the feed package, version 0.3.0, which is available under the MIT license at \url{https://github.com/fault-intolerant/feed}.
Its settings are the same for all codes and noise models.
The data behind Fig.~\ref{fig:results} and the numbers in the text are available on Zenodo at \url{https://doi.org/10.5281/zenodo.25834416}.

\bibliography{references}

\end{document}